\documentclass[twocolumn,superscriptaddress,nofootinbib]{revtex4-1}
\usepackage{mathptmx}
\usepackage{amsmath}
\usepackage{bm}
\usepackage{xcolor}
\usepackage{graphicx}
\usepackage{hyperref}
\usepackage{placeins}
\usepackage[T1]{fontenc}
\usepackage{newtxmath}

\begin{document}
\title{Peak heights of arbitrary infection compartments in SIR-type epidemics}

\author{Benjamin F. Maier}
\homepage{https://benmaier.org}
\affiliation{PyMC Labs, \href{https://www.pymc-labs.com}{www.pymc-labs.com}}

\begin{abstract}
Planning health care capacities during a transient epidemic requires accurate predictions of the peaks of compartments of infected individuals, such as the number of infectious, symptomatic, or hospitalized individuals. In the SIR model, the simplest mathematical description of such an epidemic, the maximum prevalence is known in closed form and depends on the basic reproduction number only. For similar models with an arbitrary generation time distribution, this solution has been shown to hold for a weighted prevalence, which we refer to as the natural prevalence. This natural prevalence typically cannot be observed directly, however, and the peak of an observable prevalence generally does not follow the known result.
Here, we use the fact that any two prevalence definitions are moving averages of the same incidence curve to show that the peak prevalence of any compartment $X$ follows from the peak of the natural prevalence, to leading order, by scaling it with the ratio of the mean sojourn time in $X$ and the mean generation time.
A second-order correction that contains the variances of the two averaging kernels and the curvature of the incidence peak is accurate to within a few percent up to large reproduction numbers in simulations of models with gamma-distributed latent and infectious periods.
Neither approximation holds for compartments that act on a longer time scale than the incidence peak, such as hospital or intensive care wards, for which we derive a separate closed form for exponentially distributed stays.
Our results are restricted to homogeneously mixing populations.
\end{abstract}

\maketitle

The outbreak size of an epidemic in a homogeneously mixing population does not depend on how infectiousness is distributed over the course of an infection, but only on the basic reproduction number $\mathcal R_0$ \cite{kermack_contributions_1927,breda_formulation_2012}. The same holds for the entire trajectory of the SIR model in the plane of susceptible and infected individuals, provided that every infected individual is counted with the share of their infectiousness that still lies ahead of them. For compartmental models, this weighted sum of the infected compartments and its peak were derived in Ref.~\cite{feng_final_2007} (see also Ref.~\cite{avram_review_2021}), and for an arbitrary distribution of the generation time in Ref.~\cite{earn_epidemic_2025}, where the quantity was named the epidemic momentum. We will refer to it as the \textit{natural prevalence}, because it counts infected individuals in a way that reduces the underlying integro-differential equations to a remarkably simple form. Its peak is the peak prevalence of the SIR model for any distribution of the generation time.

The natural prevalence is not what is observed directly, however. What matters in practice is the prevalence of specific compartments, e.g., the number of individuals that are infectious or that occupy a hospital bed at the same time, and such a prevalence coincides with the natural prevalence only in special cases such as the SIR model \cite{feng_final_2007,earn_epidemic_2025}. In Ref.~\cite{feng_final_2007}, it was noted that it ``is not clear whether it is possible to derive similar formulas using the usual sum'' of the compartments. In general, the time course of an epidemic, and with it the peak of a compartment, depends on the shape of the distributions that are involved \cite{fowler_simple_2015}. For models without a latent period in which individuals are equally infectious during an infectious period with an arbitrary distribution, the time course of the infectious compartment was derived in Ref.~\cite{fowler_simple_2015} for $\mathcal R_0-1\ll1$ and for $\mathcal R_0\gg1$, resulting in a factor of two between the peaks for a fixed and for an exponentially distributed infectious period close to the threshold. For models with several infectious stages, it was shown in Ref.~\cite{tverskoi_approximating_2026} that the prevalence and the natural prevalence become moving averages of the same incidence curve in the limit of many stages. There, corrections were also derived from the curvature of the incidence curve at its maximum. Yet, a relation between the peak of an arbitrary compartment and the peak of the natural prevalence that holds for arbitrary distributions and intermediate values of $\mathcal R_0$ is missing.

\begin{figure*}
  \includegraphics[width=\textwidth]{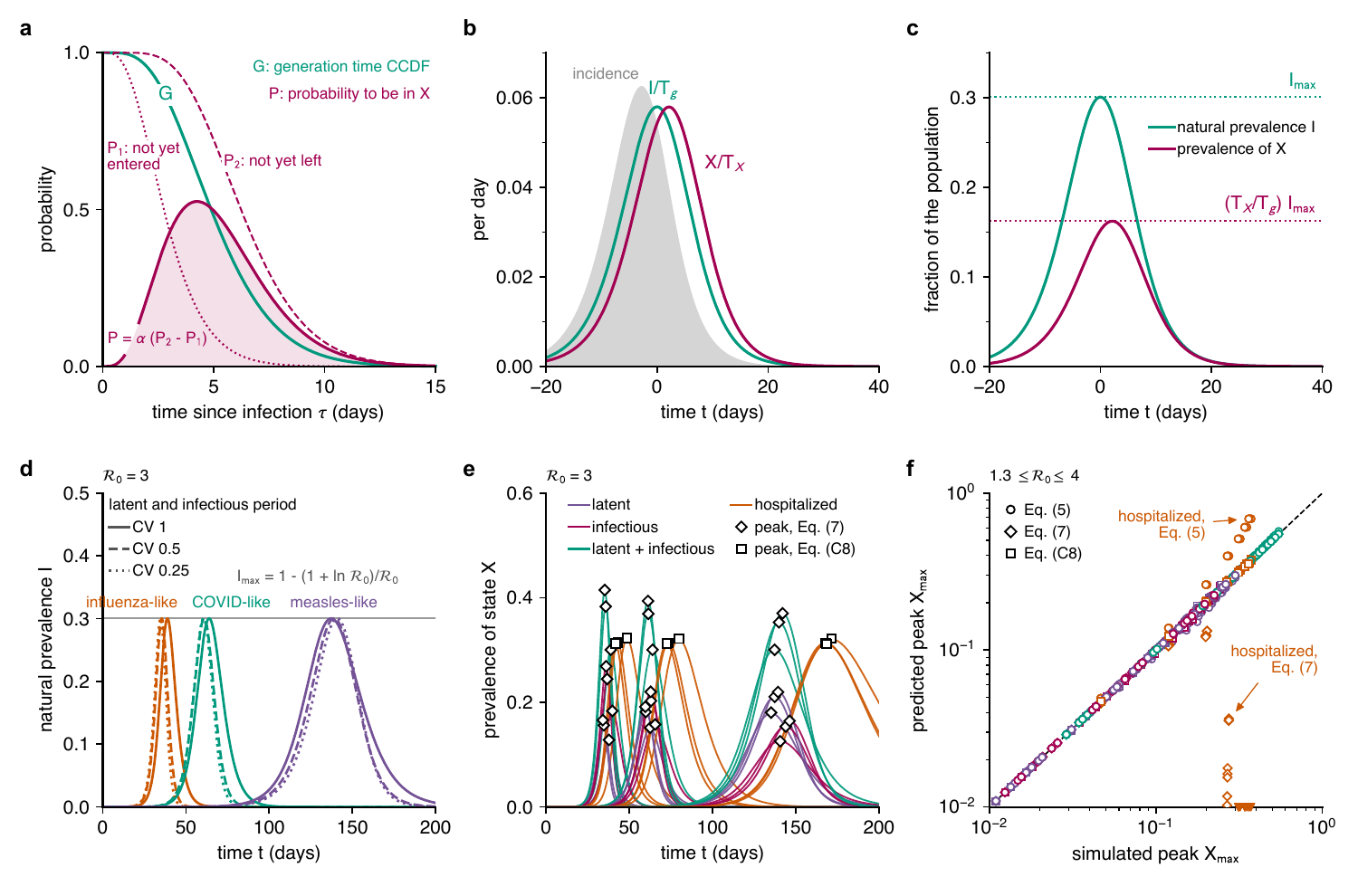}
  \caption{Natural prevalence and prevalence of compartments. (a)--(c) Both prevalences as moving averages of the incidence, for the COVID-like parameter set at $\mathcal R_0=3$ (see App.~\ref{app:simulations}). (a) Kernel $G(\tau)$ of the natural prevalence (teal), equal to the complementary cumulative distribution function (CCDF) of the generation time, and kernel $P(\tau)=\alpha\,[P_2(\tau)-P_1(\tau)]$ of compartment $X$ (magenta, shaded). For example, $X$ could count the number of symptomatic individuals, where $\alpha=0.8$ would mean only 80\% of infectious individuals develop symptoms, $P_1$ is the probability of not having developed symptoms yet (dotted) and $P_2$ is the probability that the symptoms have not ended yet (dashed). (b) Incidence (gray) and the two moving averages $I/T_g$ and $X/T_X$, Eqs.~\eqref{eq:natural} and~\eqref{eq:compartment}. (c) Natural prevalence $I$ and prevalence $X$ of the symptomatic compartment. The dotted lines mark the peak of the natural prevalence, Eq.~\eqref{eq:Imax}, and the corresponding scaled result for $X$, Eq.~\eqref{eq:scaling}. In (b) and (c), time is measured relative to the peak of the natural prevalence. (d)--(f) Nine models, which combine three sets of mean latent and infectious periods, labeled influenza-like (orange), COVID-like (teal), and measles-like (violet) in (d), with gamma-distributed periods with a coefficient of variation $\mathrm{CV}=1$, $0.5$, and $0.25$ (see Table~\ref{tab:models}). (d) Natural prevalence $I(t)$ at $\mathcal R_0=3$. The time courses differ, but all curves peak at $I_\mathrm{max}$ (gray line). (e) Prevalence $X(t)$ of the latent compartment (violet), the infectious compartment (magenta), the two compartments combined (teal), and a compartment with a long stay, labeled hospitalized (orange), for all nine models at $\mathcal R_0=3$. The symbols mark the predicted peaks at the times of the simulated peaks, i.e., Eq.~\eqref{eq:correction} with the curvature of Eq.~\eqref{eq:curvature} for the latent compartment, the infectious compartment, and the two combined (diamonds), and Eq.~\eqref{eq:expstay} for the hospitalized compartment (squares). (f) Predicted peak as a function of the simulated peak for all models and compartments and seven values of $\mathcal R_0$ between $1.3$ and $4$, with colors as in (e). Shown are Eq.~\eqref{eq:scaling} (circles) and Eq.~\eqref{eq:correction} (diamonds) for every peak, and Eq.~\eqref{eq:expstay} (squares) for every compartment with an exponentially distributed stay. For the hospitalized compartment, Eqs.~\eqref{eq:scaling} and~\eqref{eq:correction} fail (labeled symbols off the diagonal), whereas Eq.~\eqref{eq:expstay} follows the simulated peaks. Triangles on the lower axis mark peaks of the hospitalized compartment for which Eq.~\eqref{eq:correction} is negative. Note that for $\mathrm{CV}=1$, Eq.~\eqref{eq:expstay} only has a solution for $\mathcal R_0\lesssim4.1$, which is why larger values of $\mathcal R_0$ are not shown (see App.~\ref{app:simulations}). The dashed line marks equality.}
  \label{fig:schematic}
\end{figure*}

Here, we extend the moving-average argument of Ref.~\cite{tverskoi_approximating_2026} from two specific kernels to arbitrary ones, using that the natural prevalence and the prevalence of any compartment are moving averages of the same incidence curve. To leading order, we find a scaling between the two peaks that contains the result of Ref.~\cite{fowler_simple_2015} for $\mathcal R_0-1\ll1$ and the factor of two as special cases. We further derive a correction that contains the variances of the two averaging kernels and an effective curvature of the incidence peak. We also show that both results fail for compartments where individuals remain for a long time, such as hospital wards. For such compartments, we give an upper bound and, for exponentially distributed stays, a separate closed form. An overview of these results for nine models is shown in Fig.~\ref{fig:schematic}d--f. Note that all results are restricted to homogeneously mixing populations.

We consider the model of Kermack and McKendrick \cite{kermack_contributions_1927}, of which the SIR model is a special case, for an infectious disease that spreads in a large, homogeneously mixing population without demographic turnover (see App.~\ref{app:model} for a recapitulation). With $S(t)$ being the fraction of individuals that are susceptible at time $t$, the incidence $i(t)=-\mathrm dS/\mathrm dt$ is the fraction of the population that becomes infected per unit time. The model is fixed by $\mathcal R_0$ and by the probability density $g(\tau)$ of the generation time, i.e., of the time between the infection of an individual and any secondary infection that they cause, see Eq.~\eqref{eq:law}. The natural prevalence is given by
\begin{align}
  I(t) = \int_0^\infty G(\tau)\, i(t-\tau)\,\mathrm d\tau,
  \qquad G(\tau)=\int_\tau^\infty g(\tau')\,\mathrm d\tau',
  \label{eq:natural}
\end{align}
and counts every infected individual with the share $G(\tau)$ of their infectiousness that still lies ahead of them \cite{earn_epidemic_2025}. Equivalently, $I(t)$ is the prevalence of a hypothetical compartment that individuals enter when they are infected and leave after a time that is drawn from $g(\tau)$, so that the mean time spent in it is the mean generation time $T_g=\int_0^\infty G(\tau)\,\mathrm d\tau$. As a function of $S$, the natural prevalence follows the phase-plane solution of the SIR model for any $g(\tau)$  \cite{earn_epidemic_2025}, see Eq.~\eqref{eq:phaseplane}. According to Eqs.~\eqref{eq:system}, $\mathrm dI/\mathrm dt=\Lambda\,(S-1/\mathcal R_0)$, where the force of infection $\Lambda$ is nonnegative, regardless of the shape of $g(\tau)$. The maximum is therefore reached when $S=1/\mathcal R_0$ for every $g(\tau)$, and from Eq.~\eqref{eq:phaseplane} we find
\begin{align}
  I_\mathrm{max} = 1 - \frac{1+\ln \mathcal R_0}{\mathcal R_0}
  \label{eq:Imax}
\end{align}
in the limit $S_0\rightarrow1$, where $1-S_0$ is the fraction of the population that is infected when the epidemic starts. For the SIR model, $I(t)$ is the prevalence of infectious individuals. In general, $I(t)$ is not the prevalence of any compartment that the model contains.

The prevalence of an observable compartment has the same form as Eq.~\eqref{eq:natural}. We consider a compartment that a fraction $\alpha$ of the infected individuals enters. For these individuals, $P_1(\tau)$ is the probability of not having entered the compartment yet a time $\tau$ after their infection, and $P_2(\tau)$ is the probability of not having left it yet. The probability that an infected individual is in the compartment is therefore $P(\tau)=\alpha\,[P_2(\tau)-P_1(\tau)]$, and the prevalence is given by
\begin{align}
  X(t) = \int_0^\infty P(\tau)\, i(t-\tau)\,\mathrm d\tau.
  \label{eq:compartment}
\end{align}
The natural prevalence is the special case $\alpha=1$, $P_1=0$, and $P_2=G$. We will refer to $G$ and $P$ as kernels. With $T_X=\int_0^\infty P(\tau)\,\mathrm d\tau=\alpha\left(T_2-T_1\right)$ being the adjusted mean sojourn time in the compartment (scaled with the fraction $\alpha$ of infected individuals that enter it), where $T_1$ and $T_2$ are the mean times after infection at which the compartment is entered and left, the quantities $I/T_g$ and $X/T_X$ are moving averages of the incidence, weighted with the probability distributions $G/T_g$ and $P/T_X$ (see Fig.~\ref{fig:schematic}a,b). Note that although the model is formulated in terms of integrals here, it includes the compartmental models that are commonly formulated as systems of ordinary differential equations. In these models, individuals leave every compartment at a constant rate, so that the times at which a compartment is entered and left are sums of exponentially distributed waiting times, which determine $g(\tau)$ and the kernel $P(\tau)$ of every compartment.

\begin{figure}
  \includegraphics[width=\columnwidth]{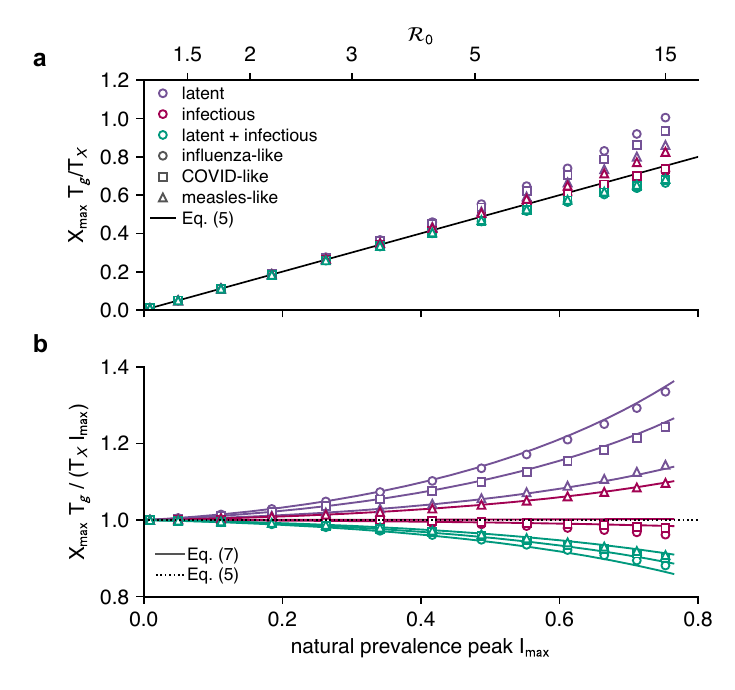}
  \caption{Peak prevalence $X_\mathrm{max}$ of compartments as a function of the peak of the natural prevalence $I_\mathrm{max}$ for three models with gamma-distributed latent and infectious periods. Shown are simulation results for the latent compartment (violet), the infectious compartment (magenta), and the two compartments combined (teal) of the influenza-like (circles), COVID-like (squares), and measles-like (triangles) parameter set, for 13 values of $\mathcal R_0$ between $1.15$ and $15$ each (top axis). (a) Peaks rescaled with $T_g/T_X$. The black line marks Eq.~\eqref{eq:scaling}. (b) Ratio of the simulated peak and Eq.~\eqref{eq:scaling}. The solid lines show $1-\kappa T_g(v_X-v_g)/I_\mathrm{max}$ according to Eqs.~\eqref{eq:correction} and~\eqref{eq:curvature}. In both panels, $I_\mathrm{max}$ was evaluated for the initial condition of the simulations (see App.~\ref{app:simulations}).}
  \label{fig:collapse}
\end{figure}

In order to relate the two peaks, we assume that near its maximum the incidence can locally be written as $i(t)=a\,e^{rt}$, with a growth rate $r$ that is small compared with the inverse width of the kernels. Eqs.~\eqref{eq:compartment} and~\eqref{eq:natural} then yield
\begin{align}
  X(t) &= a\,e^{rt}\int_0^\infty P(\tau)\,e^{-r\tau}\,\mathrm d\tau \nonumber\\
       &\approx a\,e^{rt}\left[T_X-r\int_0^\infty \tau P(\tau)\,\mathrm d\tau\right], \nonumber\\
  I(t) &\approx a\,e^{rt}\left[T_g-r\int_0^\infty \tau G(\tau)\,\mathrm d\tau\right],
  \label{eq:expansion}
\end{align}
where we used $e^{-r\tau}\approx1-r\tau$. In an environment where $r\rightarrow0$, we therefore have $X=(T_X/T_g)\,I$ independent of $t$, which carries over to the maximum, such that
\begin{align}
  X_\mathrm{max} \approx \frac{T_X}{T_g}\, I_\mathrm{max},
  \label{eq:scaling}
\end{align}
as illustrated in Fig.~\ref{fig:schematic}c. Two special cases of Eq.~\eqref{eq:scaling} are known. For a model without a latent period where individuals are equally infectious during an infectious period of fixed duration, we have $T_X/T_g=2$, i.e., the factor of two of Refs.~\cite{fowler_simple_2015,tverskoi_approximating_2026}. For $\mathcal R_0\rightarrow1$, where $I_\mathrm{max}\approx(\mathcal R_0-1)^2/2$, Eq.~\eqref{eq:scaling} reduces to leading order to the peak prevalence that was derived in Ref.~\cite{fowler_simple_2015} for weak epidemics in models without a latent period, and Eq.~\eqref{eq:expansion} extends the expansion that is used there from one kernel to two.

In order to test Eq.~\eqref{eq:scaling}, we simulated three models with gamma-distributed latent and infectious periods and mean generation times between 3 and 11 days, labeled influenza-like, COVID-like, and measles-like, for values of $\mathcal R_0$ between slightly above one and 15 (see App.~\ref{app:simulations}). For each model, we measured the peak prevalence of the latent compartment, of the infectious compartment, and of the two compartments combined. We find that the peaks of all nine prevalence curves collapse onto Eq.~\eqref{eq:scaling} for small and intermediate values of $\mathcal R_0$ (see Fig.~\ref{fig:collapse}a). For larger $\mathcal R_0$, the curves fan out (see Fig.~\ref{fig:collapse}b), with latent compartments that peak higher than Eq.~\eqref{eq:scaling} predicts and combined compartments that peak lower.

\begin{figure*}
  \includegraphics[width=\textwidth]{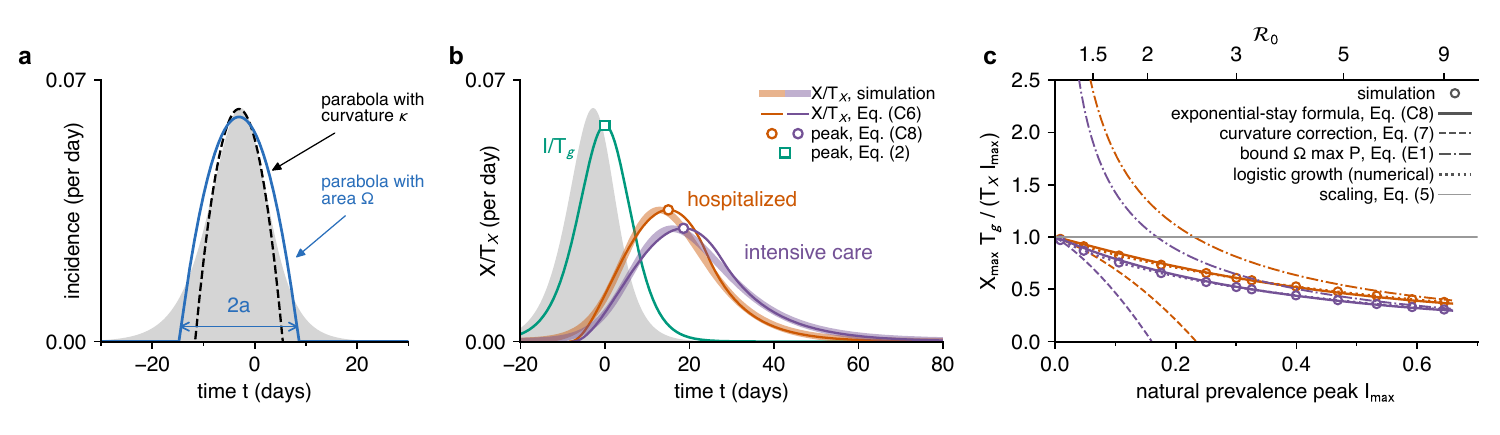}
  \caption{Approximations of the incidence and compartments with long stays, for the COVID-like model. (a) Incidence at $\mathcal R_0=3$ (gray) with the parabola of Eq.~\eqref{eq:parabola}, with $h$ and $\kappa$ from Eqs.~\eqref{eq:hkappa} and~\eqref{eq:curvature} (dashed), which underlies Eq.~\eqref{eq:correction}, and the parabola on a finite support with half-width $a$ and area $\Omega$ (blue), which underlies Eq.~\eqref{eq:expstay}. (b) Incidence, $I/T_g$, and $X/T_X$ of two compartments with long stays, labeled hospitalized (orange) and intensive care (violet), at $\mathcal R_0=3$ (see App.~\ref{app:longstays}). Thick lines are simulation results, thin lines show Eq.~\eqref{eq:expstay-solution}, and circles mark Eq.~\eqref{eq:expstay}. The square marks $I_\mathrm{max}/T_g$, the height that both curves would reach if Eq.~\eqref{eq:scaling} held. (c) Ratio of the simulated peak $X_\mathrm{max}$ and Eq.~\eqref{eq:scaling} as a function of $I_\mathrm{max}$ for 12 values of $\mathcal R_0$ between $1.15$ and $9$ (top axis). Shown are simulation results (circles), Eq.~\eqref{eq:expstay} (solid lines), Eq.~\eqref{eq:correction} (dashed lines), the bound Eq.~\eqref{eq:bound} (dash-dotted lines), and the numerical result for an incidence following basic logistic growth (dotted lines). The gray horizontal line marks Eq.~\eqref{eq:scaling}. In (a) and (b), time is measured relative to the peak of the natural prevalence.}
  \label{fig:longstays}
\end{figure*}

Beyond the limit $r\rightarrow0$, the two prevalences differ by more than the factor $T_X/T_g$, and we need to know how the incidence is curved at its maximum. Since the incidence is not known in closed form for general $g(\tau)$, we approximate it around its maximum to second order,
\begin{align}
  i(t) \approx h-\kappa\left(t-t_0\right)^2,
  \label{eq:parabola}
\end{align}
i.e., by a parabola with height $h$ and curvature $\kappa$ that peaks at time $t_0$ (see Fig.~\ref{fig:longstays}a). A moving average of this parabola with a kernel of variance $v$ is again a parabola, whose maximum is lower by $\kappa v$ and delayed by the mean of the kernel (see App.~\ref{app:correction}). Hence, we have $X_\mathrm{max}/T_X=h-\kappa v_X$ and $I_\mathrm{max}/T_g=h-\kappa v_g$, where $v_X$ and $v_g$ are the variances of the probability distributions $P/T_X$ and $G/T_g$, and eliminating $h$ yields
\begin{align}
  X_\mathrm{max} = \frac{T_X}{T_g}\, I_\mathrm{max} - \kappa\, T_X \left(v_X - v_g\right).
  \label{eq:correction}
\end{align}
A compartment therefore peaks higher than Eq.~\eqref{eq:scaling} predicts if its kernel is narrower than $G$ and lower if it is wider. Both parameters of the parabola follow from the natural prevalence. Its maximum yields the height. Its second derivative at the maximum is fixed exactly by the model, $\mathrm d^2I/\mathrm dt^2=-\mathcal R_0\,i_*^2$, with $i_*$ being the incidence at that time, and yields the curvature, such that
\begin{align}
  h = \frac{I_\mathrm{max}}{T_g}+\kappa v_g, \qquad
  \kappa = \frac{\mathcal R_0\, i_*^2}{2T_g},
  \label{eq:hkappa}
\end{align}
where $i_*=h-\kappa m_g^2$ and $m_g$ is the mean of $G/T_g$, see App.~\ref{app:correction}, Eq.~\eqref{eq:curvature}. Within this approximation, height and curvature of the incidence peak hence follow from $\mathcal R_0$ and the first three moments of the generation time alone. For a generation time of fixed duration, Eq.~\eqref{eq:hkappa} agrees to leading order with the results of Refs.~\cite{wilson_second_1944,wilson_epidemic_1944} for this case. For the three models, $h$ agrees with the simulated maximum of the incidence to within $2\%$ for $\mathcal R_0\lesssim5$. Note that $\kappa$ is an effective curvature approaching the curvature of the simulated incidence for $\mathcal R_0-1\ll1$ and is smaller for large $\mathcal R_0$. For an infectious period of fixed duration, Eq.~\eqref{eq:correction} reduces to first order in $\kappa$ to the first-order correction of Ref.~\cite{tverskoi_approximating_2026}. We find that Eqs.~\eqref{eq:correction} and~\eqref{eq:hkappa} capture the deviations from Eq.~\eqref{eq:scaling} (see Fig.~\ref{fig:collapse}b). With the correction, the simulated peaks of all nine prevalence curves deviate from the prediction by $<1\%$ for $\mathcal R_0\lesssim5$ and by $<3\%$ for $\mathcal R_0\leq15$. The correction has no effect, however, where the kernel of a compartment has nearly the same variance as $G$. This is the case for the infectious compartments of two of the three models, where deviations of a few percent remain at large $\mathcal R_0$.

The compartments considered so far have kernels that are about as wide as $G$. This is different for compartments with long stays. In order to see how Eqs.~\eqref{eq:scaling} and~\eqref{eq:correction} perform there, we added two such compartments to the COVID-like model, labeled hospitalized and intensive care, which individuals enter about two weeks after their infection and where they stay for about ten days on average (see App.~\ref{app:longstays}). We find that both equations describe these compartments only close to the epidemic threshold, i.e., for $\mathcal R_0\lesssim1.3$ (see Fig.~\ref{fig:longstays}c). The same holds for the hospitalized compartment of the nine models of Fig.~\ref{fig:schematic}f, where Eq.~\eqref{eq:scaling} lies above the simulated peaks and Eq.~\eqref{eq:correction} far below them. Eq.~\eqref{eq:correction} overcorrects and becomes negative, which is unsurprising given that these kernels reach far beyond the incidence peak, where the second-order expansion of the incidence is negative. One limit can be stated nonetheless. Since $P(\tau)$ does not exceed its maximum and the incidence integrates to the outbreak size $\Omega$, we have $X_\mathrm{max}\leq\Omega\max_\tau P(\tau)$ for any compartment and any $\mathcal R_0$ (Eq.~\eqref{eq:bound}). The simulated peaks approach this bound for large $\mathcal R_0$, because the epidemic then passes quickly as compared to the time that individuals spend in the compartment, so that $X(t)$ follows the kernel itself.

The parabola of Eq.~\eqref{eq:parabola} is not suited for such kernels, because it quickly becomes negative away from the maximum and does not contain all infections. For compartments with an exponentially distributed stay, we therefore describe the incidence by a second approximation, a parabola which is zero outside a finite duration $2a$ and whose area is the outbreak size $\Omega$, with $a$ following from $I_\mathrm{max}$ (see Fig.~\ref{fig:longstays}a). At its maximum, this parabola is flatter than the actual incidence, but it accounts for every infection. The closed form that follows from it (see App.~\ref{app:expstay}) agrees with the simulated peaks of both compartments to within about $3\%$ (see Fig.~\ref{fig:longstays}b,c) and returns the peaks of the hospitalized compartment of all nine models to the diagonal of Fig.~\ref{fig:schematic}f, but can only be evaluated up to a value of $\mathcal R_0$ that depends on the generation time and underestimates the peak if the delay between infection and entry is distributed more widely than the stay. All equations that are needed to evaluate Eqs.~\eqref{eq:scaling}, \eqref{eq:correction}, and~\eqref{eq:expstay} are collected in App.~\ref{app:summary}.

Regarding the correction, Eq.~\eqref{eq:correction} rests on a second-order expansion of the incidence around its peak, which is a poor approximation over the width of the kernels for large $\mathcal R_0$. We therefore do not expect the agreement that we found for the three models at large $\mathcal R_0$ to hold for other kernels. The compartments with long stays are a counterexample. For an infectious period of fixed duration and large $\mathcal R_0$, the corrections of Ref.~\cite{tverskoi_approximating_2026} and the result of Ref.~\cite{fowler_simple_2015} for $\mathcal R_0\gg1$ are more accurate than Eq.~\eqref{eq:correction}.

All results were obtained for deterministic models of homogeneously mixing populations, and were tested for gamma-distributed periods with constant infectiousness only. In the one structured model that we looked at, the age-structured model of Ref.~\cite{maier_outbreak_2026} with contact matrices of eight countries, the simulated peaks of the total prevalence of infected individuals were lower than Eq.~\eqref{eq:scaling} for all countries and all values of $\mathcal R_0$, by up to a factor of two for $\mathcal R_0-1\ll1$ (see App.~\ref{app:age}). This is because the natural prevalence of the structured model does not reach $I_\mathrm{max}$ as given by Eq.~\eqref{eq:Imax}. If the simulated peak of the natural prevalence is used in Eq.~\eqref{eq:scaling} instead of Eq.~\eqref{eq:Imax}, the peaks of the compartments follow it as well as in the homogeneous version of the model. In this model, population structure hence lowers the peak of the natural prevalence, but does not change how the compartments scale with it. We also want to stress that the parameter sets used here are illustrative. Whether the remaining deviations can be traced back to the asymmetry of the incidence peak, and how the results have to be modified for structured populations, will have to be addressed in future studies.

\section*{Acknowledgments}
B.F.M.\ thanks PyMC Labs for providing the freedom that makes it possible to keep working on research like this.

\section*{Declaration of AI use}
The research for this paper was performed by the author, who guided the large language model (LLM) Claude Fable 5.2 (Anthropic) for large parts of it. The formulation of the model and of the natural prevalence as presented in App.~\ref{app:model}, the scaling Eq.~\eqref{eq:scaling} for arbitrary compartments, and the argument that leads to it were derived by the author in late 2025. Fable 5.2 found in simulations that Eq.~\eqref{eq:scaling} does not hold in general, in particular not for compartments with long stays. Subsequently, the author guided Fable 5.2 to approximate the incidence curve by a parabola, both as an expansion around its maximum and with its area fixed to the outbreak size. Based on this request, Fable 5.2 derived the curvature correction Eq.~\eqref{eq:correction}, including the exact relation that fixes the curvature, Eqs.~\eqref{eq:hkappa} and~\eqref{eq:curvature}, as well as the bound Eq.~\eqref{eq:bound} and the closed form for exponentially distributed stays, Eq.~\eqref{eq:expstay}. It further wrote the code for the simulations and figures, where the peaks of the age-structured model for the eight countries were obtained with the code of Ref.~\cite{maier_outbreak_2026}, searched the literature for related results, and wrote the manuscript, which the author revised. Derivations and numerical results were checked by independent instances of the same LLM and by the LLM \texttt{gpt-6-astra} (OpenAI), which also reviewed the manuscript adversarially. Errors that these checks revealed were corrected. The reviews by \texttt{gpt-6-astra} are documented in the file \texttt{REVIEW\_gpt-6-astra.md} of the code \cite{maier_code_peak_2026}, together with responses that were written by Fable 5.2 and are informed by the author, including the points that we did not follow. The author takes full responsibility for the content of this paper.

\section*{Data and Code Availability}
All code and data used and produced in this study can be found on \emph{Zenodo} \cite{maier_code_peak_2026}.

\vspace{0pt plus 1filll}
\bibliography{main}

\appendix

\section{Model and natural prevalence}
\label{app:model}
Here, we recapitulate the model of Kermack and McKendrick \cite{kermack_contributions_1927} and the results on its weighted prevalence that are used in the main text, following Refs.~\cite{breda_formulation_2012,earn_epidemic_2025}. The epidemic starts at $t=0$, when a fraction $1-S_0$ of the population is infected at once, i.e., $S(t)=1$ for $t<0$. For $t\geq0$, the epidemic is governed by
\begin{align}
  F(t) = \int_0^\infty g(\tau)\left[1-S(t-\tau)\right]\mathrm d\tau = -\frac{1}{\mathcal R_0}\ln\frac{S(t)}{S_0},
  \label{eq:law}
\end{align}
where the second equality is the model in its integrated form \cite{kermack_contributions_1927,breda_formulation_2012} and the first equality defines the removed fraction $F(t)$ of Ref.~\cite{earn_epidemic_2025}. Eq.~\eqref{eq:law} can be read as follows: The fraction $1-S(t-\tau)$ of the population has been infected for at least a time $\tau$, so that $F(t)$ counts every infected individual with the share of their infectiousness that they have already spent, and the probability of still being susceptible decays exponentially with this quantity. An individual contributes fully to the removed fraction once they have caused all of their infections. Differentiating Eq.~\eqref{eq:law} with respect to time yields $\mathrm dS/\mathrm dt=-\Lambda S$ with the force of infection
\begin{align}
  \Lambda(t) = \mathcal R_0\frac{\mathrm dF}{\mathrm dt}
  = \mathcal R_0\int_0^\infty g(\tau)\, i(t-\tau)\,\mathrm d\tau,
  \label{eq:foi}
\end{align}
where the incidence $i(t)$ includes the contribution $(1-S_0)\,\delta(t)$ of the initial infections. With $I=1-S-F$, we therefore have \cite{earn_epidemic_2025}
\begin{align}
  \frac{\mathrm dS}{\mathrm dt} &= -\Lambda S, \nonumber\\
  \frac{\mathrm dI}{\mathrm dt} &= \Lambda S-\frac{\Lambda}{\mathcal R_0}, \label{eq:system}\\
  \frac{\mathrm dF}{\mathrm dt} &= \frac{\Lambda}{\mathcal R_0}, \nonumber
\end{align}
which has the structure of the SIR model. In fact, Eqs.~\eqref{eq:system} are the SIR model if $g(\tau)$ is an exponential distribution with mean $T_g$, because then $\Lambda=\mathcal R_0 I/T_g$. For any other $g(\tau)$, $\Lambda$ and $I$ are different weighted integrals over the past incidence, so that the force of infection is not a function of $I$ alone and Eqs.~\eqref{eq:system} are not closed. This is why the time course of an epidemic generally differs from the one of the SIR model.

The fraction $I$ is a prevalence, since integrating $F$ by parts yields Eq.~\eqref{eq:natural}. We refer to $I(t)$ as the natural prevalence because it is the prevalence of the hypothetical compartment that is described in the main text. With the interpretation as a weighted count of the infected individuals, it was defined for general $g(\tau)$ and named the epidemic momentum in Ref.~\cite{earn_epidemic_2025}. For compartmental models with exponentially or Erlang-distributed stages, it coincides with a weighted sum of the infected compartments whose relation to $S$ and whose peak were derived in Ref.~\cite{feng_final_2007} (see also Ref.~\cite{avram_review_2021}). For the SEIR model with exponentially distributed latent and infectious periods, it is the prevalence of latent and infectious individuals combined \cite{feng_final_2007,earn_epidemic_2025}. Since $F=-\ln(S/S_0)/\mathcal R_0$ according to Eq.~\eqref{eq:law}, the natural prevalence is a function of $S$ alone,
\begin{align}
  I = 1 - S + \frac{1}{\mathcal R_0}\ln\frac{S}{S_0},
  \label{eq:phaseplane}
\end{align}
which is the phase-plane solution of the SIR model and holds for any $g(\tau)$ \cite{earn_epidemic_2025}. According to Eqs.~\eqref{eq:system}, the natural prevalence reaches its maximum when $S=1/\mathcal R_0$, and in the limit $S_0\rightarrow1$ this maximum is Eq.~\eqref{eq:Imax}. Likewise, $I$ returns to zero when $S$ has reached $1-\Omega$, where the outbreak size $\Omega$ solves the final-size equation $\Omega=1-S_0\exp(-\mathcal R_0\Omega)$ \cite{kermack_contributions_1927,breda_formulation_2012}, so that neither $I_\mathrm{max}$ nor $\Omega$ depends on the shape of $g(\tau)$.

\section{Curvature correction}
\label{app:correction}
Here, we derive Eq.~\eqref{eq:correction} and the effective curvature. We continue the expansion to second order, i.e., we use $i(t-\tau)\approx i(t)-\tau\,i'(t)+\tau^2i''(t)/2$ in Eq.~\eqref{eq:compartment}, where the first two terms correspond to Eq.~\eqref{eq:expansion} with $r=i'(t)/i(t)$. We denote as
\begin{align}
  m_X &= \frac{1}{T_X}\int_0^\infty \tau P(\tau)\,\mathrm d\tau, \nonumber\\
  v_X &= \frac{1}{T_X}\int_0^\infty \tau^2 P(\tau)\,\mathrm d\tau - m_X^2
  \label{eq:moments}
\end{align}
the mean and the variance of the probability distribution $P/T_X$, and as $m_g$ and $v_g$ the respective quantities of $G/T_g$, which follow from the moments of the generation time as $m_g=\left<\tau^2\right>/(2T_g)$ and $v_g=\left<\tau^3\right>/(3T_g)-m_g^2$ with $T_g=\left<\tau\right>$. With this, we find
\begin{align}
  \frac{X(t)}{T_X} &\approx i(t)-m_X\,i'(t)+\frac{v_X+m_X^2}{2}\,i''(t) \nonumber\\
  &\approx i(t-m_X)+\frac{v_X}{2}\,i''(t-m_X),
  \label{eq:secondorder}
\end{align}
i.e., to this order, the prevalence of a compartment follows the incidence, delayed by the mean of the kernel and flattened according to its width. Let $h$ be the maximum of the incidence, which is reached at time $t_0$, and $\kappa=-i''(t_0)/2$ its curvature at the maximum (see Fig.~\ref{fig:longstays}a). The compartment then peaks at $t_0+m_X$ with $X_\mathrm{max}/T_X=h-\kappa v_X$. Since the same holds for the natural prevalence, we can eliminate $h$ and find Eq.~\eqref{eq:correction}. The peak of a compartment is shifted by $m_X-m_g$ relative to the peak of the natural prevalence.

An effective value of the curvature follows from an exact property of the natural prevalence. Differentiating the second of Eqs.~\eqref{eq:system} once more and evaluating the result at $S=1/\mathcal R_0$ yields $\mathrm d^2I/\mathrm dt^2=-\mathcal R_0\, i_*^2$, where $i_*$ is the incidence at the time at which the natural prevalence peaks. As Eq.~\eqref{eq:secondorder} gives $\mathrm d^2I/\mathrm dt^2=-2\kappa T_g$ at the peak and $i_*=h-\kappa m_g^2$ to the same order, we have
\begin{align}
  \kappa = \frac{\mathcal R_0\, i_*^2}{2T_g}, \qquad
  i_* - \kappa\left(v_g-m_g^2\right) = \frac{I_\mathrm{max}}{T_g},
  \label{eq:curvature}
\end{align}
which is a quadratic equation for $i_*$ that contains only $\mathcal R_0$ and the first three moments of the generation time (see App.~\ref{app:summary} for its solution). For the SIR model, $v_g=m_g^2$ and Eq.~\eqref{eq:curvature} reduces to $i_*=I_\mathrm{max}/T_g$, which is exact and therefore more of a sanity check than a result. For a model without a latent period in which individuals are equally infectious during an infectious period of fixed duration $T_\mathrm{inf}$, where $T_X=T_\mathrm{inf}$, $T_g=T_\mathrm{inf}/2$, $v_X=T_\mathrm{inf}^2/12$, and $v_g=T_\mathrm{inf}^2/18$, Eq.~\eqref{eq:correction} reduces to first order in $\kappa$ to $X_\mathrm{max}\approx2I_\mathrm{max}\left(1-\lambda^2/72\right)$ with $\lambda^2=2\kappa T_\mathrm{inf}^2/h$, which is the first-order correction of Ref.~\cite{tverskoi_approximating_2026}. There, the curvature was taken from the simulated epidemic curve or replaced by a bound, whereas Eq.~\eqref{eq:curvature} yields an effective curvature from $\mathcal R_0$ and the generation time alone. This effective curvature need not coincide with the curvature at the maximum of the incidence.

\section{Compartments with an exponentially distributed stay}
\label{app:expstay}
Here, we derive a closed form for the peak of a compartment that a fraction $\alpha$ of the infected individuals enters after a delay with mean $m_D$ and variance $v_D$ and leaves after an exponentially distributed stay. The second-order expansion $h-\kappa(t-t_0)^2$ of the incidence around its maximum, on which Eq.~\eqref{eq:correction} rests, describes the top of the incidence curve, which is what matters for compartments that individuals pass through quickly. If individuals stay for a long time, the compartment contains, at its peak, individuals who were infected over a large part of the epidemic, so that the total number of infections matters instead. Averaging the expansion over such a kernel reproduces Eq.~\eqref{eq:correction}, which becomes negative for long stays because the expansion is negative outside its zeros. Setting the expansion to zero outside its zeros avoids this, but the resulting parabola contains considerably fewer infections than the outbreak size $\Omega$ unless $\mathcal R_0$ is large. We therefore describe the incidence by a parabola whose area is $\Omega$ and whose width is fixed by $I_\mathrm{max}$, and proceed in four steps.

First, we approximate the incidence by a parabola on a finite support,
\begin{align}
  i(t) \approx \frac{3\Omega}{4a^3}\left[a^2-(t-t_0)^2\right] \quad\text{for } |t-t_0|\leq a,
  \label{eq:areaparabola}
\end{align}
and $i(t)=0$ otherwise. Its area is the outbreak size $\Omega$, its variance is $a^2/5$, and its curvature is $\kappa=3\Omega/(4a^3)$.

Second, we fix the half-width $a$ by the peak of the natural prevalence. Since Eq.~\eqref{eq:secondorder} is exact for a parabola, $I/T_g$ peaks at $3\Omega/(4a)-\kappa v_g$, i.e.,
\begin{align}
  \frac{I_\mathrm{max}}{T_g} = \frac{3\Omega}{4a}\left(1-\frac{v_g}{a^2}\right).
  \label{eq:halfwidth}
\end{align}
Here, we neglected that the parabola is cut off at $|t-t_0|=a$, which is justified if $G$ decays within the support and becomes a poor approximation where $a^2$ approaches $3v_g$. Eq.~\eqref{eq:halfwidth} is a cubic equation for $1/a$ that has two positive roots if $2\sqrt{3v_g}\,I_\mathrm{max}<T_g\Omega$, a single one in the case of equality, and none otherwise. We take the smaller root, $1/a=\left(2/\sqrt{3v_g}\right)\sin\left[\arcsin\left(2\sqrt{3v_g}\,I_\mathrm{max}/(T_g\Omega)\right)/3\right]$, which tends to $4I_\mathrm{max}/(3T_g\Omega)$ for $v_g\rightarrow0$.

Third, we approximate the inflow into the compartment. For the individuals who enter, $P_1(\tau)$ is the probability of not having entered yet, so that the delay between infection and entry has the probability density $f_D(\tau)=-\mathrm dP_1/\mathrm d\tau$. Of the individuals who were infected a time $\tau$ ago, the fraction $\alpha f_D(\tau)\,\mathrm d\tau$ enters within $\mathrm d\tau$, so that the inflow is
\begin{align}
  j(t) = \alpha\int_0^\infty f_D(\tau)\,i(t-\tau)\,\mathrm d\tau.
\end{align}
The integral has the area $\Omega$, the mean $t_0+m_D$, and the variance $a^2/5+v_D$, because the delay and the time of infection are independent. We replace it by the parabola with the same area, mean, and variance, i.e., by a parabola with half-width $a_J$ that satisfies $a_J^2/5=a^2/5+v_D$. In terms of the time $u=t-t_0-m_D+a_J$ since the inflow started, we find
\begin{align}
  j \approx \alpha J(u), \qquad J(u)=\kappa_J\,u\left(2a_J-u\right) \quad\text{for } 0\leq u\leq2a_J,
  \label{eq:inflow}
\end{align}
with $a_J=\sqrt{a^2+5v_D}$ and $\kappa_J=3\Omega/(4a_J^3)$.

Fourth, we solve for the prevalence. Individuals leave the compartment at rate $1/T_s$, where $T_s=T_X/\alpha$ is the mean stay of those who enter, so that
\begin{align}
  \frac{\mathrm dX}{\mathrm du} = \alpha J(u)-\frac{X}{T_s}, \qquad X(0)=0.
  \label{eq:expstay-ode}
\end{align}
The solution is
\begin{align}
  X(u) = \kappa_J T_X\Big[&-u^2+2\left(a_J+T_s\right)u \nonumber\\
  &-2T_s\left(a_J+T_s\right)\left(1-e^{-u/T_s}\right)\Big]
  \label{eq:expstay-solution}
\end{align}
for $u\leq2a_J$. After that, the inflow has ended and the prevalence decays exponentially with rate $1/T_s$. According to Eq.~\eqref{eq:expstay-ode}, the prevalence peaks where $X=T_s\alpha J=T_XJ$. Inserting Eq.~\eqref{eq:expstay-solution} into this condition yields
\begin{align}
  \frac{u}{a_J+T_s} = 1-e^{-u/T_s}.
\end{align}
With $u=(a_J+T_s)\,\omega$, this is a final-size equation for $\omega$, and its solution gives the time $u_*$ of the peak. Inserting $u_*$ into $X_\mathrm{max}=T_XJ(u_*)$, we find
\begin{align}
  X_\mathrm{max} &= \kappa_J\, T_X\, u_*\left(2a_J-u_*\right), \nonumber\\
  u_* &= \left(a_J+\frac{T_X}{\alpha}\right)\omega, \label{eq:expstay}\\
  \omega &= 1-\exp\left[-\left(1+\frac{\alpha\,a_J}{T_X}\right)\omega\right], \nonumber
\end{align}
where $a_J=\sqrt{a^2+5v_D}$ and $\kappa_J=3\Omega/(4a_J^3)$ are the half-width and the curvature of the inflow parabola and $a$ follows from Eq.~\eqref{eq:halfwidth}. The equation for $\omega$ is the final-size equation of an epidemic with basic reproduction number $1+\alpha\,a_J/T_X$, for which accurate approximations in closed form exist \cite{maier_outbreak_2026}.

The peak always lies within the support of the inflow, $u_*<2a_J$. For $T_s\ll a_J$, Eq.~\eqref{eq:expstay} reduces to $X_\mathrm{max}=T_X\kappa_J\left(a_J^2-T_s^2\right)$, i.e., to the moving average of the inflow parabola with a kernel of variance $T_s^2$, which is a sanity check. If the distribution of the delay is much wider than the incidence parabola, $5v_D\gg a^2$, we have $a_J\approx\sqrt{5v_D}$, i.e., the inflow no longer depends on the shape of the incidence, so that Eq.~\eqref{eq:expstay} tends to the peak of $\Omega P(\tau)$ for a kernel whose delay distribution is replaced by a parabola with variance $v_D$, compare Eq.~\eqref{eq:bound}. Note that $a$ cannot become arbitrarily small, since the root of Eq.~\eqref{eq:halfwidth} that we take fulfills $a^2\geq3v_g$.

\section{Simulations}
\label{app:simulations}
We tested Eqs.~\eqref{eq:scaling} and~\eqref{eq:correction} on models in which the latent period and the infectious period are gamma distributed with means $T_\mathrm{lat}$ and $T_\mathrm{inf}$ and the same coefficient of variation CV, and in which individuals are equally infectious throughout the infectious period. The kernel of the latent compartment $P_\mathrm{lat}(\tau)$ is then the survival function of the latent period, the kernel of the infectious compartment is $P_\mathrm{inf}(\tau)=\int_0^\tau f_\mathrm{lat}(\tau')\,G_\mathrm{inf}(\tau-\tau')\,\mathrm d\tau'$ with the probability density $f_\mathrm{lat}$ of the latent period and the survival function $G_\mathrm{inf}$ of the infectious period, which we evaluated numerically, and $g(\tau)=P_\mathrm{inf}(\tau)/T_\mathrm{inf}$. The parameter sets, which we refer to as models in the main text, are listed in Table~\ref{tab:models}. We label them influenza-like, COVID-like, and measles-like after the order of magnitude of their time scales. Note that the values are illustrative round numbers and not estimates. Figs.~\ref{fig:collapse} and~\ref{fig:longstays} and, unless stated otherwise, all numbers that are reported in the appendices refer to three of these sets, namely to the influenza-like and the COVID-like set with $\mathrm{CV}=0.5$ and to the measles-like set with $\mathrm{CV}=0.3$. For each of these three parameter sets and each of 13 values of $\mathcal R_0$ that were spaced geometrically between $1.15$ and $15$, Eq.~\eqref{eq:law} was solved with $S_0=1-10^{-6}$ on a time grid with step $T_g/250$ using the trapezoidal rule, with $g$, $G$, and $P$ truncated at $14\,T_g$. The prevalence $X(t)$ was computed from Eq.~\eqref{eq:compartment} as a discrete convolution on the same grid, peaks were taken as maxima over the grid, and $T_g$ and $T_X$ were obtained by integrating the kernels numerically. We report the deviation of a simulated peak $X_\mathrm{max}^\mathrm{sim}$ from a prediction $X_\mathrm{max}$ of Eq.~\eqref{eq:scaling} or Eq.~\eqref{eq:correction} as $X_\mathrm{max}^\mathrm{sim}/X_\mathrm{max}-1$. In both equations, $I_\mathrm{max}$ was evaluated for the finite $S_0$ of the simulation according to Eq.~\eqref{eq:phaseplane}, which differs from Eq.~\eqref{eq:Imax} by a relative difference of at most $10^{-4}$. Independent implementations (ordinary differential equations for Erlang-distributed periods for the two parameter sets with $\mathrm{CV}=0.5$, and a second solver of Eq.~\eqref{eq:law} for the third) reproduced the simulated peaks to within a relative difference of $3\times10^{-4}$.

\begin{table}[b]
\caption{Parameter sets (models) of the simulations. The latent and the infectious period are gamma distributed with means $T_\mathrm{lat}$ and $T_\mathrm{inf}$ and coefficient of variation CV, which yields the mean generation time $T_g=T_\mathrm{lat}+T_\mathrm{inf}\big(1+\mathrm{CV}^2\big)/2$. The last column lists the figures in which a set is used.}
\label{tab:models}
\begin{ruledtabular}
\begin{tabular}{lccccl}
label & $T_\mathrm{lat}$ (d) & $T_\mathrm{inf}$ (d) & CV & $T_g$ (d) & Figs. \\
\hline
influenza-like & 1.5 & 2.5 & 1 & 4.0 & \ref{fig:schematic}d--f \\
 & & & 0.5 & 3.1 & \ref{fig:schematic}d--f, \ref{fig:collapse} \\
 & & & 0.25 & 2.8 & \ref{fig:schematic}d--f \\
COVID-like & 3 & 3.5 & 1 & 6.5 & \ref{fig:schematic}d--f \\
 & & & 0.5 & 5.2 & \ref{fig:schematic}--\ref{fig:longstays} \\
 & & & 0.25 & 4.9 & \ref{fig:schematic}d--f \\
measles-like & 8 & 6 & 1 & 14.0 & \ref{fig:schematic}d--f \\
 & & & 0.5 & 11.8 & \ref{fig:schematic}d--f \\
 & & & 0.3 & 11.3 & \ref{fig:collapse} \\
 & & & 0.25 & 11.2 & \ref{fig:schematic}d--f \\
\end{tabular}
\end{ruledtabular}
\end{table}

For Fig.~\ref{fig:schematic}a--c, we assumed that a fraction $\alpha=0.8$ of the infected individuals of the COVID-like set is symptomatic during the infectious period, so that the kernel of this compartment is $0.8\,P_\mathrm{inf}(\tau)$. For Fig.~\ref{fig:schematic}d--f, the nine parameter sets with $\mathrm{CV}=1$, $0.5$, and $0.25$ were simulated in the same way for $\mathcal R_0=1.3$, $1.6$, $2$, $2.5$, $3$, $3.5$, and $4$, with a time step of $T_g/200$ and a truncation at $45\,T_g$. The compartment that is labeled hospitalized there is entered after a gamma-distributed delay with a mean of $2.1\,T_g$ and $\mathrm{CV}=0.45$ and is left after an exponentially distributed stay with a mean of $1.7\,T_g$, with $\alpha=1$ (see App.~\ref{app:longstays}). For each of the 252 peaks, Fig.~\ref{fig:schematic}f shows Eqs.~\eqref{eq:scaling} and~\eqref{eq:correction}. Eq.~\eqref{eq:expstay} is shown for the 105 peaks of compartments with an exponentially distributed stay, i.e., of the hospitalized compartment and, for $\mathrm{CV}=1$, of the latent and the infectious compartment. Eq.~\eqref{eq:scaling} deviates from the simulated peak by $<3\%$ for 148 peaks, Eq.~\eqref{eq:correction} for 195 peaks, and Eq.~\eqref{eq:expstay} for 97 of the 105 peaks, including all peaks of the hospitalized compartment. For the latter, Eq.~\eqref{eq:correction} is negative for 27 peaks. At least one of the three equations is within $3\%$ for all but two peaks, which belong to the latent compartment of the influenza-like and the COVID-like set for $\mathrm{CV}=1$ at $\mathcal R_0=4$, where Eq.~\eqref{eq:correction} deviates by about $5\%$ and $3\%$, respectively. We did not include larger values of $\mathcal R_0$ because for $\mathrm{CV}=1$, Eq.~\eqref{eq:halfwidth} only has a solution for $\mathcal R_0<4.1$, $4.3$, and $4.2$ for the influenza-like, the COVID-like, and the measles-like set, respectively, so that Eq.~\eqref{eq:expstay} cannot be evaluated beyond these values.

Our code computes the means and variances of the kernels, Eq.~\eqref{eq:moments}, by numerical integration for arbitrary distributions of the generation time. For the gamma-distributed periods considered here, however, we used their closed-form expressions. Eq.~\eqref{eq:curvature} was solved for $i_*$ by taking the root that tends to $I_\mathrm{max}/T_g$ for $v_g\rightarrow m_g^2$, i.e., the one given in Eqs.~\eqref{eq:block-correction} with $q=\mathcal R_0\left(v_g-m_g^2\right)/(2T_g)$. This root is real for all $\mathcal R_0$ if $v_g\leq m_g^2$, which holds for the three parameter sets ($v_g/m_g^2=0.57$, $0.54$, and $0.43$), whereas a real solution requires $4qI_\mathrm{max}\leq T_g$ if $v_g>m_g^2$. The shift of a compartment peak relative to the peak of the natural prevalence was measured as the difference between the grid times of the two maxima, and the simulated $i_*$ as the incidence at the grid time at which the natural prevalence is largest. Deviations of $i_*$ are reported as $|i_*/i_*^\mathrm{sim}-1|$, where $i_*^\mathrm{sim}$ is the simulated value. In detail, the comparison of Eqs.~\eqref{eq:scaling} and~\eqref{eq:correction} with the simulations gives the following. The deviations from Eq.~\eqref{eq:scaling} are below $0.6\%$ for $\mathcal R_0\leq1.42$, below $3\%$ for $\mathcal R_0\leq2.19$, and below $8\%$ for $\mathcal R_0\leq3.35$. At $\mathcal R_0=15$, the latent compartments peak $14\%$--$34\%$ above Eq.~\eqref{eq:scaling}, the two compartments combined $9\%$--$12\%$ below it, and the infectious compartments deviate by between $-4\%$ and $+10\%$. As expected, the latent compartments peak above Eq.~\eqref{eq:scaling} because their kernels are narrower than $G$, and the two compartments combined peak below it because their kernels are wider. The deviations from Eq.~\eqref{eq:correction} are below $0.6\%$ for $\mathcal R_0\leq5.14$. At $\mathcal R_0=15$, the largest deviation is $1.0\%$ for the latent compartments, $2.0\%$ for the two compartments combined, and $2.4\%$ for the infectious compartments. The differences $v_X-v_g$ lie between $-0.15\,T_g^2$ and $-0.06\,T_g^2$ for the latent compartments and between $0.04\,T_g^2$ and $0.06\,T_g^2$ for the two compartments combined. For the infectious compartments of the influenza-like and the COVID-like model, $\left|v_X-v_g\right|<0.01\,T_g^2$, so that Eq.~\eqref{eq:correction} hardly differs from Eq.~\eqref{eq:scaling}. There, deviations of $2.3\%$ and $2.4\%$ remain at $\mathcal R_0=15$, and for the COVID-like model Eq.~\eqref{eq:correction} is slightly less accurate than Eq.~\eqref{eq:scaling} for 11 of the 13 values of $\mathcal R_0$. We did not test an explanation for these deviations. For the infectious compartment of the measles-like model, the deviation of $10\%$ at $\mathcal R_0=15$ is reduced to $0.1\%$. The incidence $i_*$ that Eq.~\eqref{eq:curvature} yields agrees with the simulated one to within $1.1\%$ for $\mathcal R_0\leq5.14$ and to within $4.5\%$ overall. The shift of the peaks relative to the peak of the natural prevalence agrees with $m_X-m_g$ for small $\mathcal R_0$ and deviates from it for large $\mathcal R_0$. The predicted shift lies between $-0.30\,T_g$ and $0.46\,T_g$, with the latent compartments peaking before the natural prevalence, and agrees with the simulated shift to within $0.03\,T_g$ for $\mathcal R_0\leq2.19$ and to within $0.17\,T_g$ at $\mathcal R_0=15$, where, in the worst case, a predicted shift of $-0.30\,T_g$ compares to a simulated shift of $-0.14\,T_g$. Note that at $\mathcal R_0=15$, the second-order expansion $h-\kappa(t-t_0)^2$ of the simulated incidence is positive only for $(t-t_0)^2<h/\kappa$, while the largest of the variances $v_X$ and $v_g$ of each model lies between $0.7\,h/\kappa$ and $1.5\,h/\kappa$, so that this expansion is a poor approximation of the incidence over the width of the kernels there. The effective curvature of Eq.~\eqref{eq:curvature} is considerably smaller than the curvature of the simulated incidence at large $\mathcal R_0$.

\section{Compartments with long stays}
\label{app:longstays}
The two compartments of Fig.~\ref{fig:longstays}b,c were added to the COVID-like parameter set of App.~\ref{app:simulations}. Individuals enter the first (second) one after a gamma-distributed delay with a mean of $11\,\mathrm{d}$ ($13\,\mathrm{d}$) and $\mathrm{CV}=0.45$ after their infection, and leave it after an exponentially distributed stay with a mean of $9\,\mathrm{d}$ ($12\,\mathrm{d}$), which yields $T_X/T_g=1.7$ ($2.3$). These values are illustrative as well. The variances of the two kernels are more than twenty times as large as $v_g$. In the simulations every infected individual enters the compartments, i.e., $\alpha=1$. Note that $X/T_X$ and the ratios in Fig.~\ref{fig:longstays}c do not depend on $\alpha$. We solved Eq.~\eqref{eq:law} with $S_0=1-10^{-6}$ for 11 values of $\mathcal R_0$ that were spaced geometrically between $1.15$ and $9$ and for $\mathcal R_0=3$, with a time step of $T_g/300$ and with $g$, $G$, and $P$ truncated at $150\,\mathrm{d}$. At $\mathcal R_0=3$, the simulated peaks are only about $60\%$ and $50\%$ as high as Eq.~\eqref{eq:scaling} predicts. The upper bound that is shown in Fig.~\ref{fig:longstays}c follows from Eq.~\eqref{eq:compartment}. Since $P(\tau)$ does not exceed its maximum and the incidence integrates to the outbreak size $\Omega$, we have
\begin{align}
  X_\mathrm{max} \leq \Omega\,\max_\tau P(\tau)
  \label{eq:bound}
\end{align}
for any compartment and any $\mathcal R_0$. That the prevalence follows the kernel for $\mathcal R_0\gg1$, which is why the simulated peaks approach this bound, was shown in Ref.~\cite{fowler_simple_2015} for the infectious compartment of models without a latent period in which individuals are equally infectious during the infectious period.

Eq.~\eqref{eq:expstay} was evaluated with $v_D$ equal to the variance of the delay and with $I_\mathrm{max}$ and $\Omega$ for the finite $S_0$ of the simulation, and deviations are reported as in App.~\ref{app:simulations}. In Fig.~\ref{fig:longstays}b, Eq.~\eqref{eq:expstay-solution} is drawn with $t_0=t_I-m_g$, where $t_I$ is the time of the peak of the natural prevalence, and continued by an exponential decay with mean $T_X/\alpha$ for $u>2a_J$. For the two compartments of Fig.~\ref{fig:longstays}, the simulated peaks lie up to $3.0\%$ below Eq.~\eqref{eq:expstay} for $\mathcal R_0$ up to about 3 and up to $3.1\%$ above it for larger $\mathcal R_0$, and at $\mathcal R_0=3$ they occur $12.9\,\mathrm{d}$ and $16.0\,\mathrm{d}$ after the peak of the natural prevalence, whereas $u_*$ places them $2.1\,\mathrm{d}$ and $2.6\,\mathrm{d}$ later.

For a test of Eq.~\eqref{eq:expstay} on further compartments, we combined each of the three parameter sets of App.~\ref{app:simulations} with delays with a mean of $T_g$, $2T_g$, and $4T_g$ and $\mathrm{CV}=0.3$, $0.45$, and $0.8$, as well as with no delay, and with exponentially distributed stays with a mean of $0.8\,T_g$, $1.7\,T_g$, and $4\,T_g$, for $\mathcal R_0=1.3$, $2$, $3$, $5$, and $8$ each, i.e., 450 combinations in total, using a time step of $T_g/200$ and a truncation at $50\,T_g$. The median deviation in this test was $3\%$. The deviations depend on the standard deviation $s_D=\sqrt{v_D}$ of the delay as compared to the mean stay. For $s_D<T_X/2$ (240 combinations), all deviations are below $7\%$, and for $s_D<T_X$ (330 combinations) they are below $10\%$ in $95\%$ of the cases and reach $17\%$ at most. For $s_D\geq2T_X$ and $\mathcal R_0\geq3$, none of 27 combinations is within $10\%$, with a median deviation of $29\%$ and a largest deviation of $54\%$, the simulated peak being above Eq.~\eqref{eq:expstay}. For the hospitalized and the intensive-care compartment, $s_D/T_X$ is $0.55$ and $0.49$. The results hardly depend on the parameter set (the ratios of Eq.~\eqref{eq:expstay} and the simulated peak differ by $0.001$ in the median and by $0.06$ at most between the three sets), so that the test comprises about 150 distinct combinations. Eq.~\eqref{eq:halfwidth} has a solution for $\mathcal R_0<8.50$, $9.58$, and $21.65$ for the influenza-like, COVID-like, and measles-like parameter set, respectively. Our tests are furthermore limited to exponentially distributed stays and to gamma-distributed delays.

For other kernels, the bound Eq.~\eqref{eq:bound} and the numerical evaluation of the moving average for an assumed shape of the incidence curve remain. For the latter, we assumed that the cumulative incidence follows basic logistic growth, $1-S(t)=\Omega\left[1+\tanh(t/w)\right]/2$, i.e., $i(t)=\Omega\,\mathrm{sech}^2(t/w)/(2w)$, which is, to leading order, the shape of the epidemic curve for $\mathcal R_0-1\ll1$ \cite{kermack_contributions_1927,fowler_simple_2015}, chose the width $w$ such that the maximum of the moving average with $G(\tau)$ equals $I_\mathrm{max}$, and took the maximum of the moving average with $P(\tau)$ as the peak of the compartment. This reproduces the peaks of both compartments to within $<1\%$ (see Fig.~\ref{fig:longstays}c).

\section{Age-structured model}
\label{app:age}
The statement on structured populations in the main text refers to simulations of the age-structured model of Ref.~\cite{maier_outbreak_2026}, in which individuals pass through a latent compartment (mean duration $1\,\mathrm{d}$), an asymptomatic infectious compartment ($1\,\mathrm{d}$, half as infectious), and a symptomatic infectious compartment ($2\,\mathrm{d}$), all with exponentially distributed durations, and belong to one of 15 age groups that are coupled by the contact matrices of eight European countries. The basic reproduction number is the largest eigenvalue of the next-generation matrix. For 60 values of $\mathcal R_0$ between $1.1$ and $10$, we compared the peak of the total prevalence of infected individuals with the peak prevalence of the SIR model, Eq.~\eqref{eq:Imax}. Their ratio increases with $\mathcal R_0$ for every country and lies between $0.50$ and $0.93$ at $\mathcal R_0=1.1$, between $0.75$ and $0.99$ at $\mathcal R_0=2$, and between $0.96$ and $1.03$ at $\mathcal R_0=10$, irrespective of whether the epidemic was seeded in the symptomatic compartment of all age groups or along the leading eigenvector. For the homogeneous version of this model, $T_g=3.6\,\mathrm{d}$ and $T_X=4\,\mathrm{d}$ for the total prevalence, i.e., $T_X/T_g=10/9$, and Eq.~\eqref{eq:scaling} agrees with simulations of the homogeneous version to within $3.1\%$ for $\mathcal R_0$ up to $10$. In addition, we simulated the model for 12 values of $\mathcal R_0$ between $1.1$ and $10$ and recorded the peaks of the three compartments, of their sums, and of the natural prevalence, each summed over the age groups. For this model, the natural prevalence is $I=E+A+4Y/5$, where $E$, $A$, and $Y$ are the prevalences of the latent, the asymptomatic, and the symptomatic compartment. Its peak is lower than Eq.~\eqref{eq:Imax} by a factor that is the same for all compartments and that increases with $\mathcal R_0$. If $I_\mathrm{max}$ in Eq.~\eqref{eq:scaling} is replaced by this simulated peak, the peaks of all compartments and sums deviate from Eq.~\eqref{eq:scaling} by $\lesssim4\%$ for $\mathcal R_0\leq2$ for every country, and for no compartment, country, and value of $\mathcal R_0$ by more than in the homogeneous version.

\section{Summary of the three peak-height approximations}
\label{app:summary}
Here, we collect the equations that are needed to evaluate the three results, so that each of the following blocks can be used on its own. All of them require $\mathcal R_0$, the mean generation time $T_g$, and the mean time $T_X$ that an infected individual spends in the compartment. The scaling Eq.~\eqref{eq:scaling} is given by
\begin{align}
  I_\mathrm{max} &= 1-\frac{1+\ln\mathcal R_0}{\mathcal R_0}, \nonumber\\
  X_\mathrm{max} &= \frac{T_X}{T_g}\,I_\mathrm{max}.
  \label{eq:block-scaling}
\end{align}
For the curvature correction Eq.~\eqref{eq:correction}, we additionally need $m_g=\left<\tau^2\right>/(2T_g)$ and $v_g=\left<\tau^3\right>/(3T_g)-m_g^2$, where $\left<\tau^n\right>$ are the moments of the generation time, as well as the variance $v_X$ of the kernel of the compartment, see Eq.~\eqref{eq:moments}, and have
\begin{align}
  I_\mathrm{max} &= 1-\frac{1+\ln\mathcal R_0}{\mathcal R_0}, \nonumber\\
  q &= \frac{\mathcal R_0\,(v_g-m_g^2)}{2T_g}, \nonumber\\
  i_* &= \frac{2I_\mathrm{max}/T_g}{1+\sqrt{1-4qI_\mathrm{max}/T_g}}, \nonumber\\
  \kappa &= \frac{\mathcal R_0\,i_*^2}{2T_g}, \nonumber\\
  X_\mathrm{max} &= \frac{T_X}{T_g}\,I_\mathrm{max}-\kappa\,T_X\,(v_X-v_g),
  \label{eq:block-correction}
\end{align}
which requires $4q\,I_\mathrm{max}\leq T_g$.
For a compartment that a fraction $\alpha$ of the infected individuals enters after a delay with variance $v_D$ and leaves after an exponentially distributed stay with mean $T_X/\alpha$, Eq.~\eqref{eq:expstay} is evaluated, with $v_g$ as given above, as
\begin{align}
  I_\mathrm{max} &= 1-\frac{1+\ln\mathcal R_0}{\mathcal R_0}, \nonumber\\
  \Omega &= 1-\exp(-\mathcal R_0\Omega), \nonumber\\
  \frac{1}{a} &= \frac{2}{\sqrt{3v_g}}\,\sin\left[\frac13\arcsin\left(\frac{2\sqrt{3v_g}\,I_\mathrm{max}}{T_g\Omega}\right)\right], \nonumber\\
  a_J &= \sqrt{a^2+5v_D}, \nonumber\\
  \kappa_J &= \frac{3\Omega}{4a_J^3}, \nonumber\\
  \omega &= 1-\exp\left[-\left(1+\frac{\alpha\,a_J}{T_X}\right)\omega\right], \nonumber\\
  u_* &= \left(a_J+\frac{T_X}{\alpha}\right)\omega, \nonumber\\
  X_\mathrm{max} &= \kappa_J\,T_X\,u_*\,(2a_J-u_*),
  \label{eq:block-expstay}
\end{align}
which requires $2\sqrt{3v_g}\,I_\mathrm{max}<T_g\Omega$. The positive solutions of the two final-size equations in Eqs.~\eqref{eq:block-expstay} can be replaced by $1-\big(2/\sqrt[3]{R}-1\big)^3$ for $R\leq8$ and by $1$ otherwise, with $R=\mathcal R_0$ for $\Omega$ and $R=1+\alpha\,a_J/T_X$ for $\omega$, which is accurate to within $0.24\%$ \cite{maier_outbreak_2026}.

\end{document}